\documentclass[conference]{IEEEtran}
\IEEEoverridecommandlockouts

\usepackage{cite}
\usepackage{amsmath,amssymb,amsfonts}
\usepackage{graphicx}
\usepackage{booktabs}
\usepackage{multirow}
\usepackage{array}
\usepackage{xcolor}
\usepackage{url}
\usepackage[hidelinks]{hyperref}
\usepackage{algorithmic}
\usepackage{textcomp}

\begin{document}

\title{Fairness of Deep Learning Models Across Breast Density Groups in Mammography}

\author{
\IEEEauthorblockN{Yalda Zafari\IEEEauthorrefmark{1},
Shahd Soliman\IEEEauthorrefmark{1},
Essam A. Rashed\IEEEauthorrefmark{2}\IEEEauthorrefmark{3},
Ahmed Bani-Mustafa\IEEEauthorrefmark{4},
Mohamed Mabrok\IEEEauthorrefmark{1}}
\IEEEauthorblockA{\IEEEauthorrefmark{1}Department of Mathematics and Statistics, Qatar University, Doha, Qatar}
\IEEEauthorblockA{\IEEEauthorrefmark{2}Graduate School of Information Science, University of Hyogo, Kobe 650-0047, Japan}
\IEEEauthorblockA{\IEEEauthorrefmark{3}Advanced Medical Engineering Research Institute, University of Hyogo, Himeji 670-0836, Japan}
\IEEEauthorblockA{\IEEEauthorrefmark{4}Mathematics and Physics Department, College of Engineering, Australian University (AU), Safat 13015, Kuwait}
}

\maketitle

\begin{abstract}
Deep learning models have achieved strong performance in mammography-based breast cancer diagnosis, yet their reliability across clinically relevant patient subgroups remains insufficiently characterized. Breast density is a particularly important factor, as dense tissue can mask lesions and is itself an independent risk factor for breast cancer, but its effect on the fairness of modern deep learning models is comparatively underexplored. In this study, we systematically evaluate the performance of five widely used backbone architectures, ResNet18, ResNet50, DenseNet121, EfficientNet-B0, and Swin Transformer, within a shared multi-view fusion framework, across the four standard BI-RADS breast density categories (A–D) and a coarser binary (Fatty vs. Dense) grouping. Using two large-scale public datasets, CBIS-DDSM and TOMPEI-CMMD, we assess both overall performance and a max–min disparity metric to quantify subgroup-level fairness. Across all backbones and both datasets, performance declined consistently with increasing breast density, with the largest degradation observed in extremely dense tissue. DenseNet121 achieved the strongest overall performance on nearly every metric and the narrowest density-related disparity in specificity specifically, while other metrics showed no single backbone dominating both accuracy and fairness simultaneously. The Swin Transformer underperformed in absolute terms across nearly all conditions and exhibited some of the largest disparities. These findings demonstrate that breast density remains an architecture-independent pattern, though the magnitude of disparity varies by backbone. 
\end{abstract}


\section{Introduction}
Deep learning-based models have achieved remarkable success in assisting radiologists with the interpretation of medical images for breast cancer diagnosis \cite{luo2024deep}. Mammography remains the primary imaging modality for breast cancer screening, and convolutional neural networks and transformer-based architectures have reached radiologist-level performance on tasks such as lesion detection, malignancy classification, and breast density assessment. Several models have further demonstrated the potential to reduce false negatives and support earlier diagnosis \cite{eisemann2025nationwide, dembrower2023artificial}. These advances have fueled growing interest in deploying deep learning systems as second readers or triage tools within clinical screening workflows, where consistent and scalable interpretation could ease radiologists' workload and improve early detection rates.

Despite this progress, the reliability of deep learning models across different patient subgroups remains a critical concern for safe clinical deployment \cite{xu2024addressing}. Fairness in medical AI, ensuring that a model performs equitably across clinically relevant patient characteristics, is essential to prevent any subgroup from being disproportionately subjected to missed diagnoses or unnecessary follow-up procedures. Among the factors known to affect mammographic interpretation, breast density is particularly significant: dense breast tissue can mask underlying lesions, reducing diagnostic sensitivity, while also serving as an independent risk factor for breast cancer \cite{zafari2026need}. Breast density thus directly influences both diagnostic accuracy and recommended follow-up pathways, such as supplemental screening with ultrasound or MRI \cite{brown2023breast, isautier2024clinical}. While the effect of breast density on radiologist performance has been extensively studied, its impact on the fairness and reliability of modern deep learning models remains comparatively underexplored.

To address this gap, the present study investigates how deep learning classification models perform across different breast density categories. We used two large-scale public datasets (CBIS-DDSM and TOMPEI-CMMD) containing pathology-confirmed malignancy labels and breast density annotations, and evaluated performance across the four standard BI-RADS breast density categories (A: almost entirely fatty, B: scattered areas of fibroglandular density, C: heterogeneously dense, and D: extremely dense), as well as a coarser binary grouping into dense and fatty tissue. Five model architectures were benchmarked using multiple performance and fairness metrics to characterize the extent of the performance gap across density categories.

\section{Literature Review}
In recent years, several architectures have been proposed for mammography image analysis and malignancy classification. While early approaches adapted standard CNN backbones such as ResNet \cite{van2021multi, truong2023delving, isosalo2023independent}, more recent work has explored attention-based and transformer architectures to better capture diagnostically relevant regions \cite{manigrasso2025mammography}. Most recent models are designed to process multi-view mammography images, reflecting standard screening protocol, in which the craniocaudal (CC) and mediolateral oblique (MLO) views are jointly used to compensate for the information loss inherent in 2D projections of a 3D organ \cite{zafari2025multi}. Fusion of information across views has been implemented mainly at the feature level, using strategies such as gated attention, cross-view attention modules, and concatenation, with several studies further extending fusion to the four-view (bilateral CC/MLO) setting \cite{mabrok2026side}.

In parallel, a growing body of work has shown that deep models do not perform equally across demographic and clinical subgroups, including race, age, and other patient characteristics, across various medical imaging tasks. These disparities have been reported even in models achieving strong aggregate performance, raising concerns that subgroup-level underperformance can remain hidden behind favorable overall metrics. In mammography specifically, breast density is a particularly important factor: dense tissue can obscure lesions and reduce sensitivity, is an independent risk factor for breast cancer, and directly influences recommended follow-up pathways such as supplemental screening. Breast density is also known to vary significantly across racial groups \cite{zafari2026mammoclean}, meaning density-related performance gaps may compound with, rather than exist independently of other subgroup disparities already reported in the literature. This makes it a clinically meaningful yet comparatively underexplored axis for fairness evaluation.

While some studies have proposed methods to improve model performance specifically for dense breasts, such as specific preprocessing steps \cite{dai2026interpretable}, these efforts have generally focused on improving performance for dense cases in isolation, rather than systematically characterizing the gap across the full range of density categories. Other work evaluating breast density has largely centered on radiologist performance rather than deep learning models. To the best of our knowledge, no prior study has systematically evaluated the performance gap of deep learning models across breast density categories using large-scale, pathology-confirmed datasets and multiple architectures. This study aims to address this gap.

\section{Materials and Methods}

\subsection{Datasets}
This study utilized two publicly available mammography datasets: TOMPEI-CMMD \cite{kashiwada2025tompei} and CBIS-DDSM \cite{lee2017curated}. TOMPEI-CMMD is the latest curated release of the Chinese Mammography Database (CMMD) \cite{cui2021chinese}. It comprises MLO and CC breast images with each case refined through expert radiologist review and enriched with lesion-level annotations. CBIS-DDSM (Curated Breast Imaging Subset of the Digital Database for Screening Mammography) is a widely used benchmark dataset consisting of digitized screening mammograms with pathologically confirmed diagnoses, together with BI-RADS descriptors for mass shape, margin, and breast density. The two datasets were selected according to a common set of criteria: public accessibility, large-scale patient cohorts, availability of pathology-confirmed malignancy outcomes, and inclusion of breast density annotations, ensuring consistency in evaluating model performance and fairness across imaging sources. Both datasets were processed using MammoClean \cite{zafari2026mammoclean}, unified harmonization pipeline, applying the same case selection and exclusion criteria. Table \ref{tab:diag_density_joint} represents the joint distribution of breast density and diagnostic label in both datasets after preprocessing.

\begin{table}[htbp]
\centering
\caption{Joint distribution of diagnostic label and breast density category (side-based)}
\label{tab:diag_density_joint}
\begin{tabular}{llcccc}
\toprule
\textbf{Dataset} & \textbf{Diagnosis} & \textbf{A} & \textbf{B} & \textbf{C} & \textbf{D} \\
\midrule
\multirow{3}{*}{CBIS-DDSM}
 & Benign/Normal & 90  & 249 & 178 & 115 \\
 & Malignant     & 75  & 196 & 159 & 82  \\
 & \textbf{Total} & 165 & 445 & 337 & 197 \\
\midrule
\multirow{3}{*}{TOMPEI-CMMD}
 & Benign/Normal & 10 & 124 & 589  & 176 \\
 & Malignant     & 18 & 179 & 773  & 197 \\
 & \textbf{Total} & 28 & 303 & 1362 & 373 \\
\bottomrule
\end{tabular}
\end{table}

\subsection{Model Architectures}
\begin{figure}
    \centering
    \includegraphics[width=0.9\linewidth]{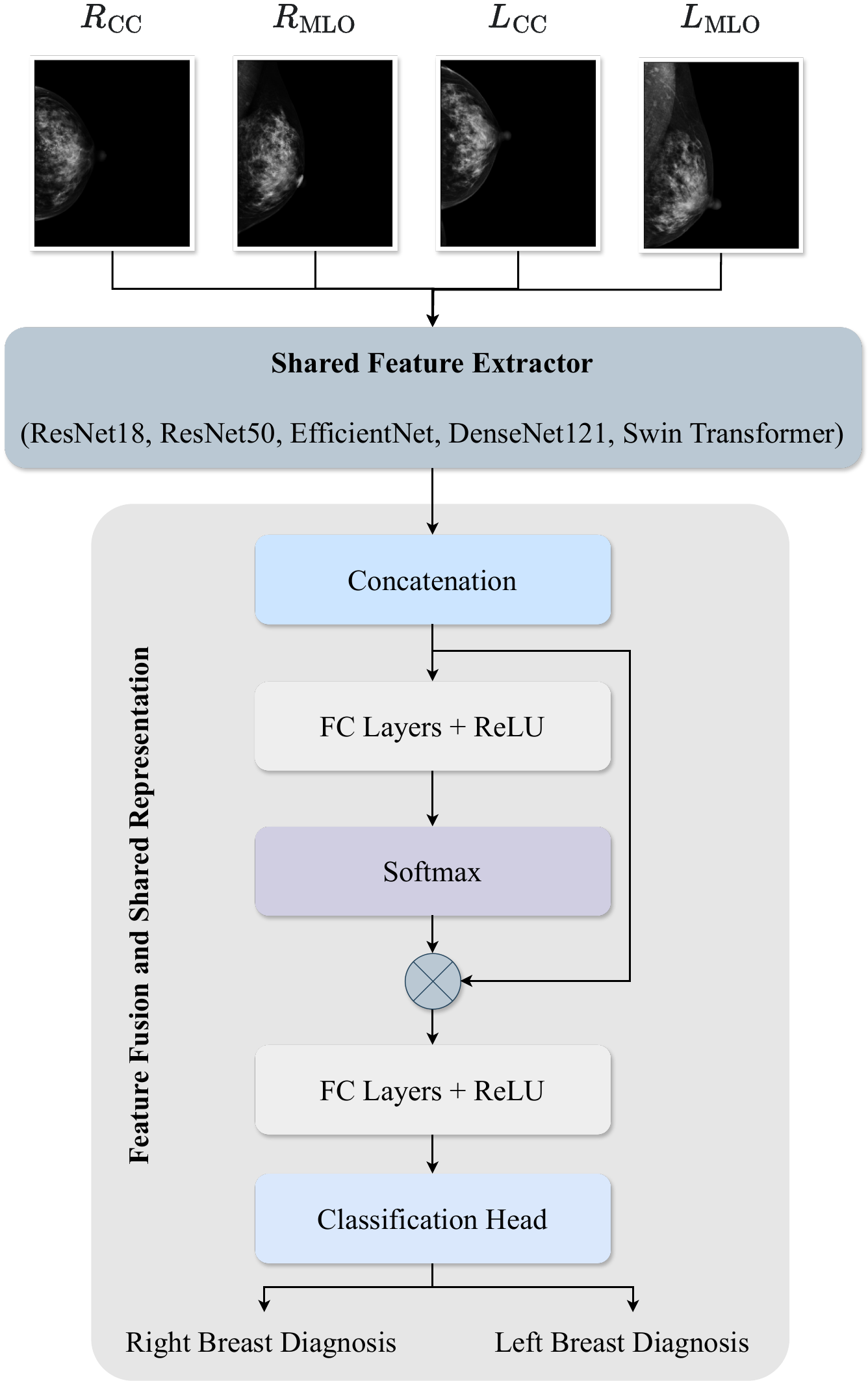}
    \caption{Overview of the proposed architecture. A shared backbone extracts features independently from all four standard mammography views (L-CC, R-CC, L-MLO, R-MLO). The resulting view-specific feature vectors are fused into a joint representation, from which two diagnostic labels, one for each breast (left and right), are predicted simultaneously.}
    \label{fig:architecture}
\end{figure}

To benchmark model performance across backbones, we adopted a multi-view architecture that jointly processes all four standard mammography views: right CC ($R_{CC}$), right MLO ($R_{MLO}$), left CC ($L_{CC}$), and left MLO ($L_{MLO}$). This configuration most closely reflects standard clinical screening practice and provides the most complete representation of the breast compared to single-view or two-view alternatives. As illustrated in Fig. \ref{fig:architecture}, each view is passed through a shared feature extractor, for which we evaluated five widely used backbones: ResNet18 \cite{he2016deep}, ResNet50 \cite{he2016deep}, DenseNet121 \cite{huang2017densely}, EfficientNet-B0 \cite{tan2019EfficientNet}, and the Swin Transformer \cite{liu2021swin}. The resulting view-specific feature vectors are concatenated and passed through a feature fusion and shared representation module, adapted from \cite{zafari2025hybrid}, in which fully connected layers with ReLU activation are followed by a softmax-weighted attention step that reweights the concatenated features before a second set of fully connected layers refines the joint representation. This fused representation is then passed to a classification head that simultaneously predicts two diagnostic labels, one for the right breast and one for the left breast, enabling the model to leverage complementary information across ipsilateral and contralateral views while preserving breast-specific diagnostic outputs.

\subsection{Implementation Details}

All datasets were preprocessed and harmonized following the same pipeline as MammoClean \cite{zafari2026mammoclean}, including DICOM normalization, laterality correction, and intensity standardization, to ensure consistency across data sources prior to model training. Mammography images from all four standard views were resized to $256 \times 256$ pixels. All models were implemented in PyTorch and trained on a single NVIDIA RTX 3090 GPU. Training was performed with a batch size of 8 for 50 epochs, using the Adam optimizer with a learning rate of $1 \times 10^{-4}$ and a weight decay of 0.05. To address class imbalance during training, a weighted cross-entropy loss was employed. To mitigate overfitting and improve generalization, several data augmentation techniques were applied, including affine transformations such as random rotation, translation, and scaling. The shared feature extractor backbones were initialized with ImageNet-pretrained weights. Model training and evaluation were performed using a 4-fold cross-validation setup. Case selection for each fold was stratified based on both the diagnostic output label and breast density category, ensuring a consistent distribution of pathology and density subgroups across all folds. For the patients without the full 4-view images, the missed views have been handled similarly to \cite{zafari2025hybrid}.

\subsection{Evaluation Criteria}

Model performance was assessed using four standard classification metrics, namely the area under the receiver operating characteristic curve (AUC), accuracy, specificity, and precision, computed both overall and stratified by breast density subgroup, following the four-category BI-RADS density classification (A--D) and a binary grouping (Fatty vs. Dense). To quantify performance disparities across density subgroups and thereby assess model fairness, we report the max--min disparity for each metric, defined as the difference between the highest and lowest subgroup-wise performance:

\begin{equation}
\Delta_{\text{max-min}} = \max_{g \in G} M_g - \min_{g \in G} M_g
\label{eq:maxmin}
\end{equation}

where $M_g$ denotes the value of a given performance metric (AUC, accuracy, specificity, or precision) for density subgroup $g$, and $G$ represents the set of breast density subgroups under consideration (either $\{A, B, C, D\}$ or $\{\text{Fatty}, \text{Dense}\}$). A larger $\Delta_{\text{max-min}}$ indicates greater performance disparity across density subgroups, and thus reduced fairness, while a value close to zero reflects more consistent model performance regardless of breast density.

\section{Results and Discussion}
Tables~\ref{tab:density4cat} and \ref{tab:densitybinary} present the performance of the five benchmarked backbones across four-category (A--D) and binary (Fatty vs. Dense) breast density subgroups, respectively, for both the CBIS-DDSM and TOMPEI-CMMD datasets. Mean and standard deviation values computed across the four cross-validation folds.

\begin{table*}[htbp]
\centering
\caption{Performance metrics (mean $\pm$ std) across breast density categories (A--D) for CBIS-DDSM and TOMPEI-CMMD datasets.}
\label{tab:density4cat}
\begin{tabular}{l l ccccc}
\toprule
\multicolumn{7}{c}{\textbf{CBIS-DDSM Dataset}} \\
\midrule
\textbf{Metric} & \textbf{Group} & \textbf{ResNet18} & \textbf{ResNet50} & \textbf{EfficientNet-B0} & \textbf{DenseNet121} & \textbf{Swin Transformer} \\
\midrule
\multirow{6}{*}{AUC} & A & 0.826 $\pm$ 0.111 & 0.815 $\pm$ 0.093 & 0.863 $\pm$ 0.080 & 0.835 $\pm$ 0.128 & 0.769 $\pm$ 0.073 \\
 & B & 0.794 $\pm$ 0.017 & 0.819 $\pm$ 0.039 & 0.821 $\pm$ 0.065 & 0.827 $\pm$ 0.047 & 0.699 $\pm$ 0.036 \\
 & C & 0.755 $\pm$ 0.055 & 0.735 $\pm$ 0.048 & 0.734 $\pm$ 0.056 & 0.758 $\pm$ 0.045 & 0.621 $\pm$ 0.066 \\
 & D & 0.726 $\pm$ 0.098 & 0.735 $\pm$ 0.095 & 0.711 $\pm$ 0.106 & 0.725 $\pm$ 0.091 & 0.592 $\pm$ 0.097 \\
 & All & 0.771 $\pm$ 0.015 & 0.777 $\pm$ 0.024 & 0.782 $\pm$ 0.033 & 0.792 $\pm$ 0.021 & 0.662 $\pm$ 0.037 \\
 & Max--Min Disparity & 0.184 $\pm$ 0.044 & 0.175 $\pm$ 0.033 & 0.224 $\pm$ 0.061 & 0.208 $\pm$ 0.131 & 0.223 $\pm$ 0.067 \\
\cmidrule(lr){1-7}
\multirow{6}{*}{Accuracy} & A & 0.749 $\pm$ 0.123 & 0.725 $\pm$ 0.061 & 0.786 $\pm$ 0.103 & 0.786 $\pm$ 0.090 & 0.667 $\pm$ 0.051 \\
 & B & 0.733 $\pm$ 0.016 & 0.759 $\pm$ 0.033 & 0.755 $\pm$ 0.034 & 0.748 $\pm$ 0.026 & 0.642 $\pm$ 0.027 \\
 & C & 0.710 $\pm$ 0.039 & 0.706 $\pm$ 0.042 & 0.691 $\pm$ 0.052 & 0.691 $\pm$ 0.059 & 0.589 $\pm$ 0.048 \\
 & D & 0.677 $\pm$ 0.087 & 0.691 $\pm$ 0.115 & 0.682 $\pm$ 0.090 & 0.699 $\pm$ 0.079 & 0.548 $\pm$ 0.088 \\
 & All & 0.720 $\pm$ 0.020 & 0.727 $\pm$ 0.026 & 0.728 $\pm$ 0.019 & 0.729 $\pm$ 0.019 & 0.615 $\pm$ 0.023 \\
 & Max--Min Disparity & 0.154 $\pm$ 0.027 & 0.145 $\pm$ 0.050 & 0.182 $\pm$ 0.069 & 0.159 $\pm$ 0.102 & 0.157 $\pm$ 0.059 \\
\cmidrule(lr){1-7}
\multirow{6}{*}{Specificity} & A & 0.845 $\pm$ 0.113 & 0.811 $\pm$ 0.072 & 0.861 $\pm$ 0.132 & 0.867 $\pm$ 0.133 & 0.660 $\pm$ 0.161 \\
 & B & 0.763 $\pm$ 0.029 & 0.802 $\pm$ 0.058 & 0.819 $\pm$ 0.021 & 0.843 $\pm$ 0.047 & 0.667 $\pm$ 0.141 \\
 & C & 0.723 $\pm$ 0.074 & 0.706 $\pm$ 0.043 & 0.726 $\pm$ 0.112 & 0.755 $\pm$ 0.097 & 0.605 $\pm$ 0.116 \\
 & D & 0.590 $\pm$ 0.217 & 0.653 $\pm$ 0.163 & 0.682 $\pm$ 0.119 & 0.719 $\pm$ 0.120 & 0.421 $\pm$ 0.213 \\
 & All & 0.733 $\pm$ 0.037 & 0.751 $\pm$ 0.032 & 0.776 $\pm$ 0.035 & 0.801 $\pm$ 0.024 & 0.605 $\pm$ 0.134 \\
 & Max--Min Disparity & 0.301 $\pm$ 0.206 & 0.248 $\pm$ 0.114 & 0.272 $\pm$ 0.066 & 0.240 $\pm$ 0.155 & 0.282 $\pm$ 0.152 \\
\cmidrule(lr){1-7}
\multirow{6}{*}{Precision} & A & 0.776 $\pm$ 0.191 & 0.737 $\pm$ 0.084 & 0.823 $\pm$ 0.142 & 0.831 $\pm$ 0.151 & 0.629 $\pm$ 0.047 \\
 & B & 0.698 $\pm$ 0.024 & 0.741 $\pm$ 0.053 & 0.745 $\pm$ 0.033 & 0.762 $\pm$ 0.049 & 0.600 $\pm$ 0.040 \\
 & C & 0.695 $\pm$ 0.062 & 0.682 $\pm$ 0.041 & 0.688 $\pm$ 0.083 & 0.700 $\pm$ 0.092 & 0.566 $\pm$ 0.038 \\
 & D & 0.601 $\pm$ 0.087 & 0.620 $\pm$ 0.123 & 0.614 $\pm$ 0.104 & 0.641 $\pm$ 0.099 & 0.486 $\pm$ 0.084 \\
 & All & 0.682 $\pm$ 0.029 & 0.696 $\pm$ 0.030 & 0.709 $\pm$ 0.018 & 0.724 $\pm$ 0.030 & 0.569 $\pm$ 0.032 \\
 & Max--Min Disparity & 0.242 $\pm$ 0.142 & 0.200 $\pm$ 0.093 & 0.288 $\pm$ 0.057 & 0.264 $\pm$ 0.166 & 0.154 $\pm$ 0.065 \\
\midrule
\multicolumn{7}{c}{\textbf{TOMPEI-CMMD Dataset}} \\
\midrule
\textbf{Metric} & \textbf{Group} & \textbf{ResNet18} & \textbf{ResNet50} & \textbf{EfficientNet-B0} & \textbf{DenseNet121} & \textbf{Swin Transformer} \\
\midrule
\multirow{6}{*}{AUC} & A & 1.000 $\pm$ 0.000 & 1.000 $\pm$ 0.000 & 1.000 $\pm$ 0.000 & 0.950 $\pm$ 0.100 & 1.000 $\pm$ 0.000 \\
 & B & 0.972 $\pm$ 0.013 & 0.954 $\pm$ 0.023 & 0.963 $\pm$ 0.011 & 0.959 $\pm$ 0.019 & 0.807 $\pm$ 0.169 \\
 & C & 0.905 $\pm$ 0.017 & 0.912 $\pm$ 0.024 & 0.906 $\pm$ 0.019 & 0.914 $\pm$ 0.015 & 0.768 $\pm$ 0.200 \\
 & D & 0.799 $\pm$ 0.069 & 0.830 $\pm$ 0.013 & 0.787 $\pm$ 0.067 & 0.826 $\pm$ 0.042 & 0.725 $\pm$ 0.191 \\
 & All & 0.904 $\pm$ 0.017 & 0.911 $\pm$ 0.018 & 0.901 $\pm$ 0.014 & 0.910 $\pm$ 0.008 & 0.769 $\pm$ 0.193 \\
 & Max--Min Disparity & 0.201 $\pm$ 0.069 & 0.171 $\pm$ 0.013 & 0.213 $\pm$ 0.067 & 0.170 $\pm$ 0.045 & 0.280 $\pm$ 0.184 \\
\cmidrule(lr){1-7}
\multirow{6}{*}{Accuracy} & A & 0.964 $\pm$ 0.071 & 0.964 $\pm$ 0.071 & 1.000 $\pm$ 0.000 & 0.964 $\pm$ 0.071 & 0.818 $\pm$ 0.144 \\
 & B & 0.914 $\pm$ 0.026 & 0.895 $\pm$ 0.052 & 0.918 $\pm$ 0.028 & 0.905 $\pm$ 0.042 & 0.749 $\pm$ 0.185 \\
 & C & 0.839 $\pm$ 0.011 & 0.845 $\pm$ 0.022 & 0.855 $\pm$ 0.011 & 0.869 $\pm$ 0.011 & 0.702 $\pm$ 0.184 \\
 & D & 0.734 $\pm$ 0.066 & 0.742 $\pm$ 0.025 & 0.725 $\pm$ 0.069 & 0.755 $\pm$ 0.025 & 0.670 $\pm$ 0.168 \\
 & All & 0.832 $\pm$ 0.018 & 0.835 $\pm$ 0.016 & 0.843 $\pm$ 0.004 & 0.855 $\pm$ 0.002 & 0.705 $\pm$ 0.179 \\
 & Max--Min Disparity & 0.237 $\pm$ 0.103 & 0.222 $\pm$ 0.082 & 0.275 $\pm$ 0.069 & 0.216 $\pm$ 0.061 & 0.165 $\pm$ 0.057 \\
\cmidrule(lr){1-7}
\multirow{6}{*}{Specificity} & A & 1.000 $\pm$ 0.000 & 1.000 $\pm$ 0.000 & 1.000 $\pm$ 0.000 & 1.000 $\pm$ 0.000 & 1.000 $\pm$ 0.000 \\
 & B & 0.873 $\pm$ 0.035 & 0.834 $\pm$ 0.071 & 0.872 $\pm$ 0.039 & 0.855 $\pm$ 0.040 & 0.777 $\pm$ 0.118 \\
 & C & 0.792 $\pm$ 0.028 & 0.797 $\pm$ 0.043 & 0.793 $\pm$ 0.022 & 0.816 $\pm$ 0.031 & 0.704 $\pm$ 0.171 \\
 & D & 0.704 $\pm$ 0.061 & 0.720 $\pm$ 0.019 & 0.685 $\pm$ 0.077 & 0.721 $\pm$ 0.050 & 0.708 $\pm$ 0.111 \\
 & All & 0.787 $\pm$ 0.018 & 0.790 $\pm$ 0.034 & 0.785 $\pm$ 0.018 & 0.805 $\pm$ 0.032 & 0.717 $\pm$ 0.148 \\
 & Max--Min Disparity & 0.297 $\pm$ 0.060 & 0.282 $\pm$ 0.015 & 0.315 $\pm$ 0.077 & 0.279 $\pm$ 0.050 & 0.327 $\pm$ 0.153 \\
\cmidrule(lr){1-7}
\multirow{6}{*}{Precision} & A & 1.000 $\pm$ 0.000 & 1.000 $\pm$ 0.000 & 1.000 $\pm$ 0.000 & 1.000 $\pm$ 0.000 & 1.000 $\pm$ 0.000 \\
 & B & 0.914 $\pm$ 0.028 & 0.890 $\pm$ 0.051 & 0.914 $\pm$ 0.028 & 0.903 $\pm$ 0.028 & 0.809 $\pm$ 0.122 \\
 & C & 0.847 $\pm$ 0.019 & 0.852 $\pm$ 0.024 & 0.852 $\pm$ 0.015 & 0.867 $\pm$ 0.012 & 0.750 $\pm$ 0.144 \\
 & D & 0.742 $\pm$ 0.058 & 0.753 $\pm$ 0.019 & 0.732 $\pm$ 0.060 & 0.761 $\pm$ 0.023 & 0.695 $\pm$ 0.139 \\
 & All & 0.841 $\pm$ 0.008 & 0.844 $\pm$ 0.020 & 0.843 $\pm$ 0.010 & 0.857 $\pm$ 0.015 & 0.752 $\pm$ 0.135 \\
 & Max--Min Disparity & 0.258 $\pm$ 0.058 & 0.246 $\pm$ 0.019 & 0.268 $\pm$ 0.060 & 0.238 $\pm$ 0.023 & 0.312 $\pm$ 0.148 \\
\bottomrule
\end{tabular}%
\end{table*}

\begin{table*}[htbp]
\centering
\caption{Performance metrics (mean $\pm$ std) across binary breast density categories (Dense vs. Fatty) for CBIS-DDSM and TOMPEI-CMMD datasets. }
\label{tab:densitybinary}
\begin{tabular}{l l ccccc}
\toprule
\multicolumn{7}{c}{\textbf{CBIS-DDSM Dataset}} \\
\midrule
\textbf{Metric} & \textbf{Group} & \textbf{ResNet18} & \textbf{ResNet50} & \textbf{EfficientNet-B0} & \textbf{DenseNet121} & \textbf{Swin Transformer} \\
\midrule
\multirow{4}{*}{AUC} & Fatty & 0.805 $\pm$ 0.015 & 0.818 $\pm$ 0.043 & 0.833 $\pm$ 0.045 & 0.835 $\pm$ 0.031 & 0.718 $\pm$ 0.032 \\
 & Dense & 0.735 $\pm$ 0.021 & 0.735 $\pm$ 0.023 & 0.725 $\pm$ 0.042 & 0.743 $\pm$ 0.049 & 0.603 $\pm$ 0.047 \\
 & All & 0.771 $\pm$ 0.015 & 0.777 $\pm$ 0.024 & 0.782 $\pm$ 0.033 & 0.792 $\pm$ 0.021 & 0.662 $\pm$ 0.037 \\
 & Max--Min Disparity & 0.070 $\pm$ 0.024 & 0.082 $\pm$ 0.053 & 0.108 $\pm$ 0.055 & 0.092 $\pm$ 0.068 & 0.116 $\pm$ 0.030 \\
\cmidrule(lr){1-7}
\multirow{4}{*}{Accuracy} & Fatty & 0.738 $\pm$ 0.026 & 0.750 $\pm$ 0.035 & 0.764 $\pm$ 0.027 & 0.759 $\pm$ 0.017 & 0.649 $\pm$ 0.018 \\
 & Dense & 0.699 $\pm$ 0.015 & 0.702 $\pm$ 0.021 & 0.688 $\pm$ 0.034 & 0.694 $\pm$ 0.052 & 0.574 $\pm$ 0.044 \\
 & All & 0.720 $\pm$ 0.020 & 0.727 $\pm$ 0.026 & 0.728 $\pm$ 0.019 & 0.729 $\pm$ 0.019 & 0.615 $\pm$ 0.023 \\
 & Max--Min Disparity & 0.039 $\pm$ 0.015 & 0.049 $\pm$ 0.029 & 0.075 $\pm$ 0.048 & 0.068 $\pm$ 0.061 & 0.075 $\pm$ 0.048 \\
\cmidrule(lr){1-7}
\multirow{4}{*}{Specificity} & Fatty & 0.785 $\pm$ 0.030 & 0.805 $\pm$ 0.047 & 0.831 $\pm$ 0.034 & 0.850 $\pm$ 0.059 & 0.666 $\pm$ 0.136 \\
 & Dense & 0.673 $\pm$ 0.073 & 0.687 $\pm$ 0.062 & 0.710 $\pm$ 0.085 & 0.741 $\pm$ 0.095 & 0.533 $\pm$ 0.144 \\
 & All & 0.733 $\pm$ 0.037 & 0.751 $\pm$ 0.032 & 0.776 $\pm$ 0.035 & 0.801 $\pm$ 0.024 & 0.605 $\pm$ 0.134 \\
 & Max--Min Disparity & 0.112 $\pm$ 0.082 & 0.119 $\pm$ 0.089 & 0.121 $\pm$ 0.104 & 0.125 $\pm$ 0.130 & 0.133 $\pm$ 0.073 \\
\cmidrule(lr){1-7}
\multirow{4}{*}{Precision} & Fatty & 0.716 $\pm$ 0.022 & 0.739 $\pm$ 0.049 & 0.764 $\pm$ 0.036 & 0.780 $\pm$ 0.062 & 0.607 $\pm$ 0.031 \\
 & Dense & 0.651 $\pm$ 0.038 & 0.656 $\pm$ 0.027 & 0.658 $\pm$ 0.045 & 0.677 $\pm$ 0.076 & 0.530 $\pm$ 0.042 \\
 & All & 0.682 $\pm$ 0.029 & 0.696 $\pm$ 0.030 & 0.709 $\pm$ 0.018 & 0.724 $\pm$ 0.030 & 0.569 $\pm$ 0.032 \\
 & Max--Min Disparity & 0.066 $\pm$ 0.028 & 0.082 $\pm$ 0.050 & 0.106 $\pm$ 0.073 & 0.118 $\pm$ 0.109 & 0.077 $\pm$ 0.024 \\
\midrule
\multicolumn{7}{c}{\textbf{TOMPEI-CMMD Dataset}} \\
\midrule
\textbf{Metric} & \textbf{Group} & \textbf{ResNet18} & \textbf{ResNet50} & \textbf{EfficientNet-B0} & \textbf{DenseNet121} & \textbf{Swin Transformer} \\
\midrule
\multirow{4}{*}{AUC} & Fatty & 0.973 $\pm$ 0.012 & 0.958 $\pm$ 0.024 & 0.966 $\pm$ 0.011 & 0.961 $\pm$ 0.023 & 0.821 $\pm$ 0.159 \\
 & Dense & 0.886 $\pm$ 0.019 & 0.898 $\pm$ 0.021 & 0.887 $\pm$ 0.015 & 0.899 $\pm$ 0.014 & 0.759 $\pm$ 0.198 \\
 & All & 0.904 $\pm$ 0.017 & 0.911 $\pm$ 0.018 & 0.901 $\pm$ 0.014 & 0.910 $\pm$ 0.008 & 0.769 $\pm$ 0.193 \\
 & Max--Min Disparity & 0.086 $\pm$ 0.012 & 0.059 $\pm$ 0.031 & 0.079 $\pm$ 0.013 & 0.061 $\pm$ 0.036 & 0.062 $\pm$ 0.039 \\
\cmidrule(lr){1-7}
\multirow{4}{*}{Accuracy} & Fatty & 0.919 $\pm$ 0.028 & 0.901 $\pm$ 0.054 & 0.925 $\pm$ 0.026 & 0.910 $\pm$ 0.043 & 0.755 $\pm$ 0.182 \\
 & Dense & 0.816 $\pm$ 0.019 & 0.823 $\pm$ 0.018 & 0.828 $\pm$ 0.008 & 0.845 $\pm$ 0.010 & 0.695 $\pm$ 0.179 \\
 & All & 0.832 $\pm$ 0.018 & 0.835 $\pm$ 0.016 & 0.843 $\pm$ 0.004 & 0.855 $\pm$ 0.002 & 0.705 $\pm$ 0.179 \\
 & Max--Min Disparity & 0.103 $\pm$ 0.028 & 0.083 $\pm$ 0.051 & 0.097 $\pm$ 0.032 & 0.065 $\pm$ 0.053 & 0.060 $\pm$ 0.037 \\
\cmidrule(lr){1-7}
\multirow{4}{*}{Specificity} & Fatty & 0.882 $\pm$ 0.034 & 0.846 $\pm$ 0.067 & 0.881 $\pm$ 0.037 & 0.866 $\pm$ 0.036 & 0.791 $\pm$ 0.118 \\
 & Dense & 0.771 $\pm$ 0.024 & 0.780 $\pm$ 0.035 & 0.768 $\pm$ 0.023 & 0.794 $\pm$ 0.034 & 0.705 $\pm$ 0.155 \\
 & All & 0.787 $\pm$ 0.018 & 0.790 $\pm$ 0.034 & 0.785 $\pm$ 0.018 & 0.805 $\pm$ 0.032 & 0.717 $\pm$ 0.148 \\
 & Max--Min Disparity & 0.111 $\pm$ 0.053 & 0.081 $\pm$ 0.038 & 0.113 $\pm$ 0.045 & 0.072 $\pm$ 0.033 & 0.090 $\pm$ 0.072 \\
\cmidrule(lr){1-7}
\multirow{4}{*}{Precision} & Fatty & 0.921 $\pm$ 0.026 & 0.899 $\pm$ 0.048 & 0.922 $\pm$ 0.025 & 0.911 $\pm$ 0.026 & 0.824 $\pm$ 0.112 \\
 & Dense & 0.826 $\pm$ 0.011 & 0.832 $\pm$ 0.019 & 0.828 $\pm$ 0.011 & 0.846 $\pm$ 0.015 & 0.739 $\pm$ 0.139 \\
 & All & 0.841 $\pm$ 0.008 & 0.844 $\pm$ 0.020 & 0.843 $\pm$ 0.010 & 0.857 $\pm$ 0.015 & 0.752 $\pm$ 0.135 \\
 & Max--Min Disparity & 0.096 $\pm$ 0.034 & 0.067 $\pm$ 0.044 & 0.095 $\pm$ 0.026 & 0.065 $\pm$ 0.024 & 0.085 $\pm$ 0.051 \\
\bottomrule
\end{tabular}%
\end{table*}

Across both datasets and all five backbones, model performance declined consistently as breast density increased, with density category A (almost entirely fatty tissue) yielding the highest scores and category D (extremely dense tissue) the lowest across every metric. On TOMPEI-CMMD, four of the five backbones achieved a perfect AUC of 1.000 for category A, while AUC for category D ranged from 0.725 (Swin Transformer) to 0.830 (ResNet50). On CBIS-DDSM, the same pattern held, with AUC ranging from 0.769–0.863 across backbones in category A and falling to 0.592–0.735 in category D. This monotonic degradation was mirrored in the binary Fatty-versus-Dense grouping, where Dense breasts consistently underperformed relative to Fatty breasts across accuracy, specificity, and precision for every backbone on both datasets, confirming that breast density is a persistent source of performance disparity independent of the specific stratification granularity used.

Among the five backbones, DenseNet121 achieved the strongest overall performance in nearly every metric on both datasets, indicating a favorable aggregate accuracy–fairness trade-off among the architectures evaluated. Its advantage in subgroup consistency was most consistent for specificity, where it produced the narrowest max–min disparity on both datasets (0.240 on CBIS-DDSM and 0.279 on TOMPEI-CMMD). For the other metrics its disparities were competitive but not always the smallest: on CBIS-DDSM, ResNet50 showed a narrower AUC and accuracy disparity (0.175 and 0.145, respectively) than DenseNet121 (0.208 and 0.159), and Swin Transformer showed a narrower precision disparity (0.154 vs. 0.264) despite its markedly lower absolute precision. In contrast, the Swin Transformer consistently underperformed across both datasets in absolute terms, showing the lowest overall scores on every metric, and on CBIS-DDSM it also exhibited some of the largest max–min disparities. It’s one exception was TOMPEI-CMMD accuracy, where it recorded the nominally smallest disparity (0.165); given its uniformly low and high-variance performance across all density subgroups on this metric. This overall pattern is consistent with prior evidence that transformer-based architectures are substantially more sensitive to uneven and imbalanced data distributions than convolutional architectures \cite{li2023evaluating, soliman2024deep} which may compound the effect of the underlying skew across density subgroups in datasets.

Taken together, these results indicate that breast density remains a significant confounding factor for automated mammography diagnosis regardless of backbone architecture, and that dataset characteristics also modulate the severity of this effect: TOMPEI-CMMD's higher absolute performance did not translate into proportionally smaller disparities compared to CBIS-DDSM. No single backbone dominated on both accuracy and fairness across all metrics, underscoring the importance of multi-metric evaluation, rather than aggregate performance or a single disparity figure, when assessing the clinical readiness of deep learning models for breast cancer screening.

\section{Conclusion}
This study systematically evaluated the fairness of five deep learning backbone architectures across breast density subgroups using two large-scale mammography datasets, CBIS-DDSM and TOMPEI-CMMD, processed through a common harmonization pipeline. Our results show that model performance declines consistently and substantially as breast density increases, regardless of the backbone architecture used, confirming that breast density is a persistent, direction-independent source of diagnostic disparity rather than an artifact of any single model design. Among the evaluated architectures, DenseNet121 offered the strongest overall performance on nearly every metric across both datasets. However, no backbone was uniformly best across every metric and disparity measure simultaneously, underscoring that accuracy and subgroup fairness do not necessarily track one another and must be reported separately. The Swin Transformer was consistently the weakest performer in absolute terms and, on CBIS-DDSM, among the least equitable across density subgroups, suggesting that transformer-based architectures may require additional care, such as density-aware training or targeted data balancing, when applied to mammography. Specificity emerged as the metric most affected by density-related disparity overall, pointing to an elevated false-positive risk in patients with dense breast tissue that could translate into unnecessary follow-up procedures in clinical practice. 

Taken together, these findings highlight that aggregate performance metrics alone are insufficient to assess the clinical readiness of deep learning systems for breast cancer screening, and that density-stratified, multi-metric evaluation should be considered a standard component of model validation. Future work should explore density-aware training strategies, fairness-constrained optimization, and evaluation on additional demographically diverse datasets to further mitigate the performance gaps identified here, with the ultimate goal of ensuring equitable diagnostic support for all patients, including those with dense breast tissue who are already at elevated risk of missed or delayed diagnosis.

\section*{Acknowledgments}
This work was supported under the International Research Collaboration Co-Fund (IRCC) between Qatar University and University of Hyogo, grant number IRCC-2025-633.

\bibliographystyle{IEEEtran}
\bibliography{refs}
\end{document}